\documentclass{article}

\usepackage[fontset=fandol]{ctex}
\usepackage{amsmath,amssymb,amsfonts}
\usepackage{graphicx}
\usepackage{varioref}
\usepackage[numbers,sort&compress]{natbib}
\usepackage{subfigure}
\usepackage{float}
\usepackage[justification=centering,labelsep=period]{caption}
\usepackage{tabularx}
\usepackage{textcomp}
\usepackage{xcolor}
\usepackage{setspace}
\usepackage[colorlinks=true,
            linkcolor=blue,
            citecolor=blue,
            urlcolor=blue]{hyperref}
\usepackage{cleveref}

\usepackage[
    a4paper,          %
    left=2.0cm,       %
    right=2.0cm,      %
    top=2.0cm,        %
    bottom=2.0cm,     %
    marginparwidth=0cm%
]{geometry}
\hypersetup{
  pdftitle={Quasinormal Modes and Greybody Factors of Charged de Sitter Black Holes in Conformal Killing Gravity},
  pdfauthor={Yi-wen Liu, Zong-Yao Zhang, Qing-Quan Jiang}
}

\AddToHook{env/table/begin}{%
  \ifnum\value{table}<3\relax
    \setlength{\tabcolsep}{3.6pt}%
  \fi
}

\makeatletter
\renewcommand{\maketitle}{%
  \begingroup
    \centering
    \renewcommand{\thefootnote}{\fnsymbol{footnote}}%
    \renewcommand{\@makefntext}[1]{\noindent\@makefnmark\,##1}%
    {\fontsize{14.4}{17.33}\selectfont\bfseries
     \parshape=2 0.125\linewidth 0.75\linewidth 0pt \linewidth
     \@title\par}%
    \vspace{13pt}%
    \@author\par
  \endgroup
  \setcounter{footnote}{0}%
}
\makeatother
\renewenvironment{abstract}
  {\par{\centering\fontsize{14.4}{17.33}\selectfont Abstract\par}\nobreak\ignorespaces}
  {\par}

\newcommand{\email}[2][]{%
  \footnote{Electronic address: \href{mailto:#2}{#2}#1}}

\title{Quasinormal Modes and Greybody Factors of Charged de Sitter Black Holes in Conformal Killing Gravity}
\author{%
  Yi-wen Liu\textsuperscript{1,}\email{liuyw8079@outlook.com},
  Zong-Yao Zhang\textsuperscript{1,}\email{zhangzongyao2026@126.com}, and
  Qing-Quan Jiang\textsuperscript{1,}\email[ (Corresponding author)]{qqjiangphys@yeah.net}\\
  \textsuperscript{1}\,\textit{School of Physics and Astronomy,}\\
  \textit{China West Normal University, Nanchong 637002, China}%
}
\date{}

\begin{document}
\begingroup
\hypersetup{linkcolor=black,urlcolor=black,pdfborder={0 0 0.5}}
\linespread{1.5}\fontsize{12}{14.5}\selectfont
\setlength{\parindent}{1em}
\setlength{\footnotesep}{10pt}
\renewcommand{\footnotesize}{\fontsize{10}{12}\selectfont}
\renewcommand{\footnoterule}{\kern-3pt\hrule width 36pt\kern 2.6pt}
\maketitle

\begin{abstract}
Quasinormal modes (QNMs) characterize the dynamical response of black holes to perturbations, while greybody factors (GBFs) characterize their scattering properties. We study the QNMs and GBFs of charged de Sitter black holes under perturbations by a massless neutral scalar field in conformal Killing gravity coupled to nonlinear electrodynamics (NED). We use the pseudospectral method and the WKB approximation to examine how the NED correction parameters affect the QNMs spectrum and the GBFs. We find that, when plotted against $Q$, the curves for both $\rm{Re}(\omega)$ and $\rm{-Im}(\omega)$ initially shift downward and then upward as $f_k$ increases. Moreover, increasing $a_0$ suppresses the GBFs, whereas increasing $f_k$ enhances them, consistent with the corresponding changes in the effective potential barrier. The GBFs reconstructed from the fundamental and first overtone frequencies of the photon-sphere modes agree well with those obtained using the sixth-order WKB approximation, with the agreement improving as the angular quantum number increases. These results extend the applicability of the QNM–GBF correspondence to charged de Sitter black holes in modified gravity coupled to nonlinear electrodynamics.

\end{abstract}
\clearpage
\endgroup

\section{Introduction}
As one of the most remarkable predictions of general relativity (GR), black holes have long been a central subject in gravitational physics and modern astrophysics. The direct detection of gravitational waves and the successful imaging of black hole shadows have not only provided compelling observational evidence for the existence of black holes but also opened up new avenues for testing gravitational theories in the strong-field regime~\cite{Abbott2016,Akiyama2019,Akiyama2022,LVKGW250114Spectroscopy2026}. Despite the remarkable success of GR in describing gravitational phenomena, several fundamental issues, such as spacetime singularities~\cite{Penrose1965}, the quantization of gravity~\cite{Donoghue1994}, and the nature of cosmic acceleration~\cite{Riess1998,Perlmutter1999}, continue to motivate the exploration of alternative gravitational theories. In this context, investigating the physical properties of black holes in different gravitational theories and matter-coupling frameworks can deepen our understanding of strong-field gravitational phenomena and shed light on possible deviations from their classical GR counterparts~\cite{BertiTests2015}.

The characteristic response of a black hole to external perturbations is described by quasinormal modes (QNMs), whose complex frequencies encode the oscillation frequencies and damping rates through their real and imaginary parts, respectively. Since the QNM spectrum is closely related to the geometry of the background spacetime~\cite{Cardoso2009}, it provides an important tool for investigating black hole stability, interpreting gravitational-wave ringdown signals, and testing gravitational theories~\cite{Kokkotas1999,Berti2009,Konoplya2011,Dreyer2004,BertiCardosoWill2006}. On the other hand, spacetime curvature outside the black hole induces the reflection and transmission of propagating fields, causing the Hawking radiation spectrum to deviate from that of an ideal blackbody. This scattering effect is characterized by grey-body factors (GBFs), which quantify the transmission probabilities of the corresponding field modes~\cite{Hawking1975,Page1976,RNDSGreybody2018,KonoplyaZhidenkoGreybody2026}. Although QNMs and GBFs arise from eigenvalue and scattering problems with different boundary conditions, both are governed by the same radial wave equation and effective potential for a given perturbation field~\cite{IyerWill1987}. This common mathematical structure provides a physical basis for establishing a connection between the dynamical response and scattering properties of black holes~\cite{Oshita2024,Rosato2024}.

The connection between QNMs and GBFs was explicitly established by Konoplya and Zhidenko within the Wentzel-Kramers-Brillouin (WKB) framework~\cite{konoplya2024}. In the eikonal limit, GBFs can be approximately reconstructed from the fundamental QNM frequency associated with the effective potential barrier, while the reconstruction accuracy at finite angular multipole numbers can be improved by incorporating higher-order corrections involving the first overtone frequency. This correspondence provides an alternative approach to determining the scattering properties of black holes from a limited set of QNM frequencies and has been extended to rotating black holes, regular black holes, quantum-corrected black holes, and black holes in de Sitter spacetime~\cite{KonoplyaRotating2025,RegularBHCorrespondence2025,QuantumCorrected2025,SchwarzschilddS2025,DilatonDS2026}. However, since the correspondence relies on the WKB expansion around the peak of the effective potential, its accuracy depends on the shape of the potential barrier and the choice of the QNM branch~\cite{PedrottiCalza2025}. Its applicability to modified black hole spacetimes therefore warrants further investigation.

Among various black hole spacetimes, charged de Sitter black holes exhibit a rich horizon structure and a complex perturbation spectrum. Previous studies have shown that the QNM spectrum of Reissner-Nordstr\"{o}m-de Sitter (RN-dS) black holes consists of three distinct families of modes with different physical origins, namely, photon-sphere modes, de Sitter modes, and near-extremal modes, which can dominate the decay of perturbations in different regions of the parameter space~\cite{Cardoso2018,Mo2018,Dias2018,Dias2019}. Nonlinear electrodynamics (NED), as a generalization of Maxwell electrodynamics~\cite{Born1934}, can modify the spacetime geometry, horizon structure, and effective potential of charged black holes~\cite{Bronnikov2001,Cai2004,ZhangEHdS2026}. These modifications naturally raise two questions: How does NED affect the QNM spectrum, the competition between different families of modes, and the GBFs of charged de Sitter black holes? Does the correspondence between QNMs and GBFs remain accurate when the effective potential governing both perturbation and scattering processes is modified?

To address these questions, we consider charged de Sitter black holes in conformal Killing gravity (CKG) coupled to NED. Proposed by Harada in 2023, CKG is a generalization of GR in which the cosmological constant naturally emerges as an integration constant and energy-momentum conservation follows directly from the gravitational field equations~\cite{Harada2023,ManticaMolinariCKG2024}. Within this theoretical framework, various spacetime solutions have been obtained, including singular black holes, regular black holes, and black bounces~\cite{CKGRegularBH2024,CKGBlackBounce2024}. In particular, Junior et al. constructed a class of static and spherically symmetric charged black hole solutions by coupling CKG to NED~\cite{JuniorCKG2025}. For appropriate parameter values, these black holes admit a Cauchy horizon, an event horizon, and a cosmological horizon, and recover the classical RN-dS solution in the absence of NED corrections. Although the QNM spectrum of these black holes and its implications for the strong cosmic censorship conjecture have been investigated~\cite{Deng2026}, the correspondence between QNMs and GBFs remains to be explored.

In this work, we investigate massless neutral scalar perturbations and the associated scattering properties of charged de Sitter black holes in CKG coupled to NED. We first examine the effects of the NED correction parameters on the horizon structure and effective potential. The QNM spectrum is then calculated using the pseudospectral method~\cite{Jansen2017} and the WKB approximation~\cite{SchutzWill1985,konoplya2003quasinormal}, with particular attention paid to the parameter dependence of the photon-sphere and near-extremal modes and the competition between these two families of modes. A comparison with the classical RN-dS black hole is also performed to clarify the effects of NED corrections. Subsequently, the GBFs are calculated using the sixth-order WKB approximation and reconstructed from the QNM frequencies via the QNM-GBF correspondence. By comparing the results obtained from these two approaches, we assess the accuracy and applicability of the correspondence in the black hole spacetime under consideration.

The remainder of this paper is organized as follows. In Section~\ref{sec2}, we introduce the spacetime geometry and horizon structure of the black hole. Section~\ref{sec3} presents the scalar perturbation equation, boundary conditions, and numerical methods. In Sec.~IV, we investigate the QNM spectrum and compare the results with those of the classical RN-dS black hole. Section~V is devoted to the GBFs and their correspondence with QNMs. Finally, our main findings are summarized in Sec.~VI. Throughout this paper, we adopt natural units with $G=c=1$.

\section{Spacetime geometry and horizon structure}
\label{sec2}
We consider a class of static and spherically symmetric charged de Sitter black holes in conformal Killing gravity coupled to nonlinear electrodynamics~\cite{JuniorCKG2025}, where the NED Lagrangian density is given by $\mathcal{L}(F)=F+a_0F^{f_k}$. The corresponding spacetime metric takes the form
\begin{align}
\label{eq:metricCKG}
{\rm d}s^2=-A(r){\rm d}t^2+\frac{{\rm d}r^2}{A(r)}+r^2\left({\rm d}\theta^2+\sin^2\theta\,{\rm d}\phi^2\right),
\end{align}
with the metric function
\begin{align}
\label{eq:A}
A(r)=1-\frac{2M}{r}+\frac{Q^2}{r^2}-\frac{\Lambda r^2}{3}+\frac{a_0 2^{1-f_k}Q^{2f_k}}{4f_k-3}r^{2-4f_k},
\end{align}
where $M$ and $Q$ denote the mass and charge of the black hole, respectively, and $\Lambda>0$ is the cosmological constant. The parameters $a_0$ and $f_k$ characterize the NED correction, governing its strength and radial dependence, respectively. In the limit $a_0\to0$, the metric function reduces to that of the classical RN-dS black hole~\cite{BarnesCKGElectrovac2024}. For $f_k=1$, the NED Lagrangian reduces to the linear form $\mathcal{L}(F)=(1+a_0)F$, corresponding to a rescaling of the Maxwell term. In this work, we consider $a_0>0$ and $f_k\geq1$. For $f_k>1$, the NED correction decays more rapidly than the Maxwell charge term with increasing radial distance. Throughout this work, all dimensional quantities are expressed in units of the black hole mass, and we set $M=1$.

The introduction of the NED correction modifies the spacetime geometry and consequently affects the horizon structure of the black hole~\cite{GaoNEDHorizons2021,LeeKimPark2020}. The positions of the horizons are determined by the positive roots of $A(r)=0$. Depending on the values of the black hole parameters, the metric function may admit three distinct horizons, namely, the Cauchy horizon $r_-$, the event horizon $r_+$, and the cosmological horizon $r_c$, satisfying $r_-<r_+<r_c$~\cite{BrillHayward1994}. The coincidence of two adjacent horizons determines the critical values of the black hole parameters~\cite{Fernando2013}.

For $Q=0$, the metric function~\eqref{eq:A} reduces to that of the Schwarzschild-de Sitter black hole. When the event horizon coincides with the cosmological horizon, the cosmological constant reaches its maximum value $\Lambda_{\max}$~\cite{GinspargPerry1983,Podolsky1999}. In this limiting configuration, the following conditions are satisfied:
\begin{align}
Q=0,\quad A(r)=0,\quad A'(r)=0.
\end{align}
Solving these conditions yields
\begin{align}
\Lambda_{\max}=\frac{1}{9}.
\end{align}
Similarly, when the Cauchy horizon coincides with the event horizon, the black hole reaches its extremal configuration~\cite{Romans1992,CastroMarianiToldo2023}. The corresponding extremal charge, denoted by $Q_{\max}$, can be determined by solving
\begin{align}
\label{eq:extremal_condition}
A(r)=0,\qquad A'(r)=0.
\end{align}
For a given cosmological constant, the extremal charge depends on the NED correction parameters $a_0$ and $f_k$. To characterize how close the black hole is to extremality, we introduce the normalized charge $Q/Q_{\max}$, with $Q/Q_{\max}\to1$ corresponding to the near-extremal limit. In the following sections, we investigate scalar perturbations and scattering processes in the region between the event horizon and the cosmological horizon, i.e., $r_+<r<r_c$~\cite{LiuZhu2025}.

\section{Scalar wave equation and numerical methods}
\label{sec3}
\begin{figure*}[h]
    \centering
    \subfigure{
        \includegraphics[width=0.47\textwidth]{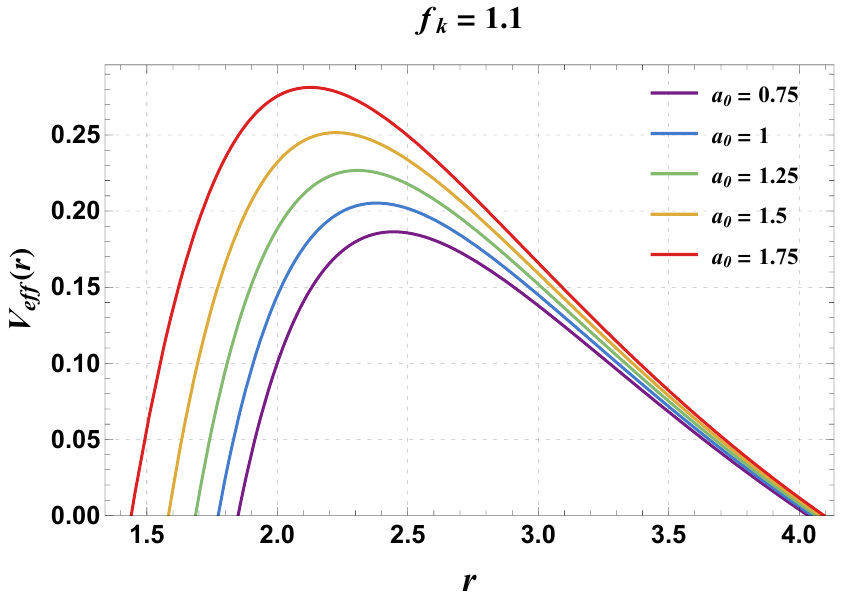}
    }\hfill
    \subfigure{
        \includegraphics[width=0.47\textwidth]{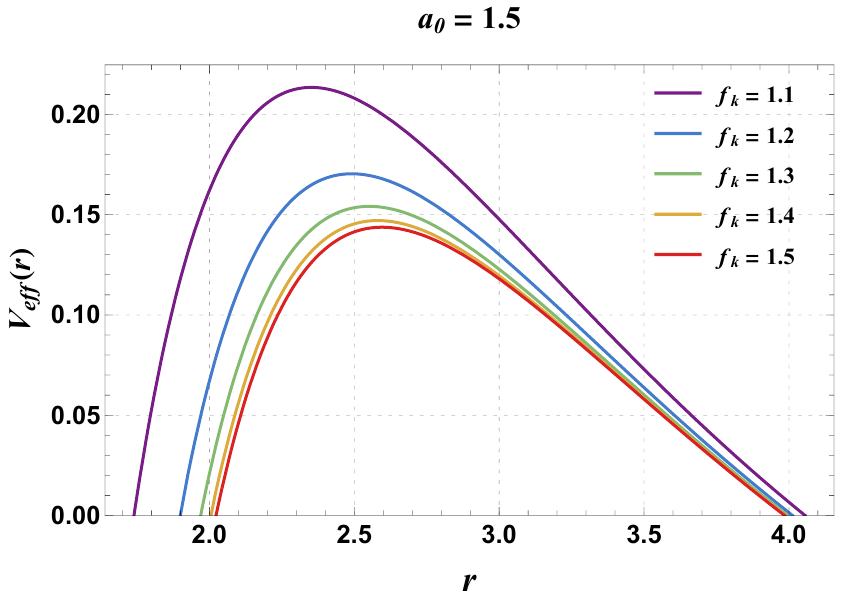}
    }
    \caption{The dependence of the effective potential $V_{\mathrm{eff}}(r)$ on $a_0$ and $f_k$ for $M=1$, $\Lambda=0.1$, $Q=0.7$, and $l=3$. The left panel shows $V_{\mathrm{eff}}(r)$ for varying $a_0$, whereas the right panel shows $V_{\mathrm{eff}}(r)$ for varying $f_k$.}
    \label{fig:potential}
\end{figure*}

Having established the spacetime geometry and horizon structure of the black hole, we now turn to its dynamical response and scattering properties under scalar perturbations. Since both the QNMs and GBFs are governed by the propagation of perturbation fields in the background spacetime, we consider a massless neutral scalar field $\Psi$, whose evolution is described by the Klein-Gordon equation~\cite{BradyEtAl1999}
\begin{align}
\nabla^{a}\nabla_{a} \Psi = 0.
\label{KG}
\end{align}
Given the static and spherically symmetric background, the scalar field can be decomposed as
\begin{align}
\Psi(t,r,\theta,\phi)
= \sum_{l,m} e^{-i\omega t} \frac{\psi(r)}{r}Y_{lm}(\theta,\phi),
\label{decomposition}
\end{align}
where $Y_{lm}(\theta,\phi)$ denotes the spherical harmonic function.
By substituting Eq.~\eqref{decomposition} into Eq.~\eqref{KG}, the Schr\"{o}dinger-like radial wave equation is obtained as
\begin{align}
\frac{{\rm d}^2 \psi(r)}{{\rm d}r_*^2} + \left[\omega^2 - V(r)\right]\psi(r) = 0 ,
\label{radial}
\end{align}
where $V(r)$ is the effective potential, given by
\begin{align}
V(r) =A(r)
\left[
 \frac{l(l+1)}{r^{2}} +\frac{A'(r)}{r}
\right],
\label{potential}
\end{align}
and $l$ is the angular quantum number. Since the effective potential governs both the QNMs and GBFs~\cite{CrispinoEtAl2013,PseudospectrumDS2024}, it is necessary to examine its dependence on the NED correction parameters. Based on Eq.~\eqref{potential}, the effective potential $V(r)$ is plotted in Fig.~\ref{fig:potential} for different values of $a_0$ and $f_k$. It can be seen that the height of the potential barrier increases with $a_0$ for fixed $f_k$, whereas it decreases with increasing $f_k$ for fixed $a_0$.

The QNM spectrum is determined by solving the radial wave equation~\eqref{radial} subject to specific boundary conditions. In the static region between the event horizon $r_+$ and the cosmological horizon $r_c$, these conditions require purely ingoing waves at the event horizon and purely outgoing waves at the cosmological horizon~\cite{Konoplya2011,ref53,ref54,ZhidenkoSdS2004}, namely,
\begin{align}
\psi(r) \sim
\begin{cases}
e^{-i\omega r_*}, & r \to r_+ \quad (r_* \to -\infty), \\
e^{i\omega r_*}, & r \to r_c \quad (r_* \to +\infty).
\end{cases}
\label{boundary}
\end{align}
The solutions satisfying these boundary conditions are known as QNMs, and the corresponding discrete complex eigenvalues $\omega$ define the QNM spectrum.
We calculate the QNM spectrum using the pseudospectral method and verify the results for the photon-sphere modes with the WKB approximation~\cite{MatyjasekOpala2017,KonoplyaZhidenkoZinhailo2019}. For the pseudospectral calculation, the radial interval $r\in[r_+,r_c]$ is mapped onto $u\in[0,1]$ through the coordinate transformation~\cite{EMGBdSScalar2021,NEDQNMPhase2026}
\begin{align}
u=\frac{r-r_+}{r_c-r_+},
\end{align}
such that the event and cosmological horizons correspond to $u=0$ and $u=1$, respectively. To incorporate the boundary conditions~\eqref{boundary}, we factor out the asymptotic behavior of the radial wave function at both horizons by writing
\begin{align}
\psi(u)=u^{-i\omega/A'(r_+)}(1-u)^{i\omega/A'(r_c)}y(u),
\end{align}
where $y(u)$ is regular at both boundaries. Substituting this expression into Eq.~\eqref{radial} yields
\begin{align}
k_0(u,\omega)y(u)+k_1(u,\omega)y'(u)+k_2(u,\omega)y''(u)=0,
\end{align}
where the coefficients $k_i(u,\omega)$ are determined by the background geometry. The resulting equation is discretized using the interpolation basis functions $C_j(u)$ satisfying $C_j(u_i)=\delta_{ji}$, where $u_i$ denotes the $i$-th Gauss-Lobatto collocation point~\cite{WeidemanReddy2000}. This procedure reduces the radial equation to a quadratic eigenvalue problem~\cite{TisseurMeerbergen2001}
\begin{align}
\left(M_0+\omega M_1+\omega^2 M_2\right)\boldsymbol{\phi}=0,
\end{align}
where $M_i$ ($i=0,1,2$) are the coefficient matrices and $\boldsymbol{\phi}$ is the vector of expansion coefficients. The QNM frequencies are obtained by solving this eigenvalue problem.

\section{Numerical results}
\label{sec4}
\subsection{Quasinormal modes}
In this subsection, we investigate the effects of the NED correction parameters on the QNM spectrum, focusing on the photon-sphere and near-extremal modes and the competition between these two families of modes.

We first consider the photon-sphere (PS) modes, which are associated with unstable circular photon orbits around the black hole~\cite{Dyatlov2012,prl31,Cardoso2009,Dyatlov2013}. The fundamental PS modes dominate in the eikonal limit and are well described by the WKB approximation~\cite{Cardoso2018}. Tables~\ref{tab:1}-\ref{tab:3} present the fundamental PS mode frequencies ($n=0$) for different values of $a_0$ and $f_k$, with $l=2$, $3$, and $4$, respectively, and fixed $M=1$, $\Lambda=0.1$, and $Q=0.4$. The results obtained using the pseudospectral method and the WKB approximation are in excellent agreement, supporting the reliability of the numerical calculations. Moreover, the discrepancy between the two methods generally decreases with increasing $l$, as expected from the improved accuracy of the WKB approximation for $l\gg n$.

\begin{table}[h]
\caption{The dominant QNMs frequency for $M=1$, $\Lambda=0.1$, $Q=0.4$, $l=2$.}
\centering
\begin{tabular}{llllll}
\hline
$f_k$ & Method & $a_0=0.5$ & $a_0=1$ & $a_0=1.5$ & $a_0=2$ \\ \hline
1    & PS  & $0.202909 - 0.041183 i$ & $0.221273 - 0.044331 i$ & $0.239879 - 0.047350 i$ & $0.258962 - 0.050248 i$ \\ %
     & WKB & $0.202908 - 0.041183 i$ & $0.221272 - 0.044331 i$ & $0.239878 - 0.047351 i$ & $0.258961 - 0.050249 i$ \\ \hline
1.25 & PS  & $0.186254 - 0.038144 i$ & $0.187971 - 0.038399 i$ & $0.189692 - 0.038650 i$ & $0.191420 - 0.038900 i$ \\ %
     & WKB & $0.186254 - 0.038144 i$ & $0.187970 - 0.038398 i$ & $0.18969 - 0.0386503 i$ & $0.191420 - 0.038899 i$ \\ \hline
1.5  & PS  & $0.184755 - 0.037911 i$ & $0.184966 - 0.037933 i$ & $0.185178 - 0.037956 i$ & $0.185390 - 0.037979 i$ \\ %
     & WKB & $0.184754 - 0.037910 i$ & $0.184966 - 0.037933 i$ & $0.185178 - 0.037955 i$ & $0.185390 - 0.037978 i$ \\ \hline
1.75 & PS  & $0.184573 - 0.037889 i$ & $0.184602 - 0.037891 i$ & $0.184632 - 0.037893 i$ & $0.184661 - 0.037894 i$ \\ %
     & WKB & $0.184573 - 0.037889 i$ & $0.184602 - 0.037890 i$ & $0.18463 - 0.0378924 i$ & $0.184661 - 0.037894 i$ \\ \hline
2    & PS  & $0.184548 - 0.037888 i$ & $0.184552 - 0.037888 i$ & $0.184557 - 0.037888 i$ & $0.184561 - 0.037888 i$ \\ %
     & WKB & $0.184547 - 0.037887 i$ & $0.184552 - 0.037887 i$ & $0.184556 - 0.037887 i$ & $0.184561 - 0.037887 i$ \\ \hline
\end{tabular}
\label{tab:1}
\end{table}

\begin{table}[h]
\caption{The dominant QNMs frequency for $M=1$, $\Lambda=0.1$, $Q=0.4$, $l=3$.}
\centering
\begin{tabular}{llllll}
\hline
$f_k$ & Method & $a_0=0.5$ & $a_0=1$ & $a_0=1.5$ & $a_0=2$ \\ \hline
1    & PS  & $0.288710 - 0.040910 i$ & $0.314576 - 0.044007 i$ & $0.340733 - 0.046976 i$ & $0.367510 - 0.049826 i$ \\ %
     & WKB & $0.288710 - 0.040910 i$ & $0.314576 - 0.044007 i$ & $0.340733 - 0.046976 i$ & $0.367510 - 0.049825 i$ \\ \hline
1.25 & PS  & $0.265202 - 0.037917 i$ & $0.267618 - 0.038167 i$ & $0.270041 - 0.038415 i$ & $0.272473 - 0.038661 i$ \\ %
     & WKB & $0.265202 - 0.037917 i$ & $0.267618 - 0.038167 i$ & $0.270041 - 0.038415 i$ & $0.272473 - 0.038661 i$ \\ \hline
1.5  & PS  & $0.263089 - 0.037687 i$ & $0.263385 - 0.037709 i$ & $0.263682 - 0.037732 i$ & $0.263980 - 0.037754 i$ \\ %
     & WKB & $0.263089 - 0.037687 i$ & $0.263385 - 0.037709 i$ & $0.263682 - 0.037731 i$ & $0.263980 - 0.037754 i$ \\ \hline
1.75 & PS  & $0.262833 - 0.037666 i$ & $0.262874 - 0.037668 i$ & $0.262915 - 0.037669 i$ & $0.262957 - 0.037671 i$ \\ %
     & WKB & $0.262833 - 0.037666 i$ & $0.262874 - 0.037667 i$ & $0.262915 - 0.037669 i$ & $0.262957 - 0.037671 i$ \\ \hline
2    & PS  & $0.262798 - 0.037665 i$ & $0.262804 - 0.037665 i$ & $0.262810 - 0.037664 i$ & $0.262816 - 0.037664 i$ \\ %
     & WKB & $0.262798 - 0.037664 i$ & $0.262804 - 0.037664 i$ & $0.262810 - 0.037664 i$ & $0.262816 - 0.037664 i$ \\ \hline
\end{tabular}
\label{tab:2}
\end{table}

\begin{table}[h]
\caption{The dominant QNMs frequency for $M=1$, $\Lambda=0.1$, $Q=0.4$, $l=4$.}
\centering
\begin{tabular}{llllll}
\hline
$f_k$ & Method & $a_0=0.5$ & $a_0=1$ & $a_0=1.5$ & $a_0=2$ \\ \hline
1    & PS  & $0.373611 - 0.040802 i$ & $0.406950 - 0.043879 i$ & $0.440639 - 0.046829 i$ & $0.475102 - 0.049659 i$ \\ %
     & WKB & $0.373611 - 0.040802 i$ & $0.406950 - 0.043879 i$ & $0.440639 - 0.046828 i$ & $0.475102 - 0.049659 i$ \\ \hline
1.25 & PS  & $0.343285 - 0.037828 i$ & $0.346399 - 0.038076 i$ & $0.349522 - 0.038323 i$ & $0.352654 - 0.038567 i$ \\ %
     & WKB & $0.34328 - 0.0378276 i$ & $0.346399 - 0.038076 i$ & $0.349522 - 0.038322 i$ & $0.352654 - 0.038566 i$ \\ \hline
1.5  & PS  & $0.340561 - 0.037599 i$ & $0.340943 - 0.037621 i$ & $0.341325 - 0.037643 i$ & $0.341708 - 0.037665 i$ \\ %
     & WKB & $0.340561 - 0.037598 i$ & $0.340943 - 0.037621 i$ & $0.341325 - 0.037643 i$ & $0.341708 - 0.037665 i$ \\ \hline
1.75 & PS  & $0.340232 - 0.037578 i$ & $0.340285 - 0.037580 i$ & $0.340338 - 0.037581 i$ & $0.340391 - 0.037583 i$ \\ %
     & WKB & $0.340232 - 0.037578 i$ & $0.340285 - 0.037579 i$ & $0.340338 - 0.037581 i$ & $0.340391 - 0.037582 i$ \\ \hline
2    & PS  & $0.340187 - 0.037576 i$ & $0.340195 - 0.037576 i$ & $0.340203 - 0.037576 i$ & $0.340211 - 0.037576 i$ \\ %
     & WKB & $0.34019 - 0.0375765 i$ & $0.340195 - 0.037576 i$ & $0.340203 - 0.037576 i$ & $0.340211 - 0.037576 i$ \\ \hline
\end{tabular}
\label{tab:3}
\end{table}

As shown in Tables~\ref{tab:1}-\ref{tab:3}, increasing $a_0$ at fixed $f_k$ and $l$ increases both $\rm{Re}(\omega)$ and $-\rm{Im}(\omega)$, leading to higher oscillation frequencies and faster damping. Increasing $f_k$ at fixed $a_0$ and $l$ produces the opposite effects. Furthermore, increasing $l$ raises the oscillation frequency but has only a weak influence on the damping rate.

\begin{figure*}[h]
    \centering
    \subfigure{
        \includegraphics[width=0.47\textwidth]{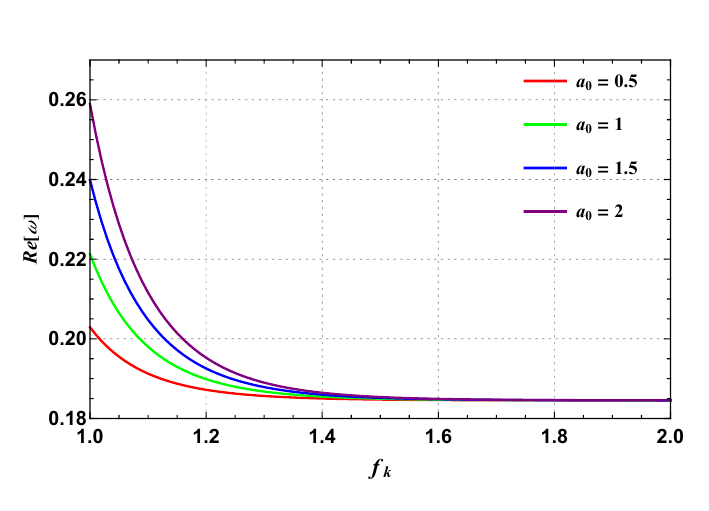}
    }\hfill
    \subfigure{
        \includegraphics[width=0.47\textwidth]{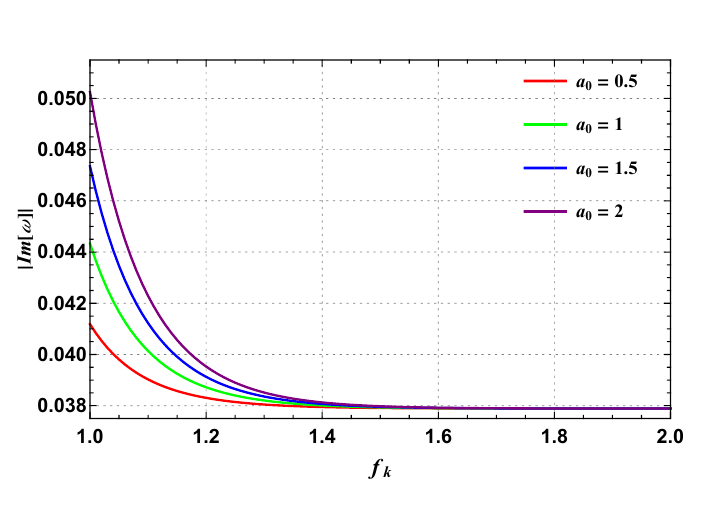}
    }
    \caption{The dependence of the dominant QNMs frequencies on $f_k$ for different values of $a_0$, with $M=1$, $\Lambda=0.1$, $Q=0.4$, $l=2$, and $n=0$. The left and right panels show $\rm{Re}(\omega)$ and $-\rm{Im}(\omega)$.}
    \label{fig:qnm_fk_dependence}
\end{figure*}

To further illustrate the dependence on the NED correction parameters, Fig.~\ref{fig:qnm_fk_dependence} shows $\rm{Re}(\omega)$ and $-\rm{Im}(\omega)$ as functions of $f_k$ for different values of $a_0$. Both quantities decrease rapidly for $f_k\lesssim1.2$ and gradually approach nearly constant values as $f_k$ increases, while their dependence on $a_0$ becomes progressively weaker.

As the charge $Q$ approaches its extremal value $Q_{\max}$, the Cauchy and event horizons tend to coincide, and another family of QNMs, known as near-extremal (NE) modes, can become dominant. An analytical expression for these modes was derived in Refs.~\cite{prl42,prl43,prl44}, and their existence in RN-dS spacetime was subsequently confirmed numerically~\cite{Cardoso2018}. The corresponding frequency is given by
\begin{align}
\omega_{\text{NE}} = -i(l+n+1)\kappa_{-} = -i(l+n+1)\kappa_{+}.
\label{wne}
\end{align}
For these modes, the $l=0$ mode dominates, and this behavior persists even away from the strict extremal limit. For $\Lambda=0.1$, $l=0$, $a_0=1.5$, $f_k=2$, and $Q/Q_{\max}=0.9999$, Eq.~\eqref{wne} gives $\omega\simeq-0.0100594i$, which is in good agreement with our numerical result $\omega\simeq-0.0102751i$, supporting the identification of this frequency as an NE mode and the applicability of the analytical expression to the black hole considered here.

Tables~\ref{tab:ne_fk} and \ref{tab:ne_a0} present the NE mode frequencies obtained using the pseudospectral method for different values of $Q/Q_{\max}$, $a_0$, and $f_k$.

\begin{table}[h]
\caption{The dominant NE modes for $M=1$, $\Lambda=0.1$, $a_0=1.5$.}
\centering
\begin{tabular}{c c c c c}
\hline
$Q/Q_{MAX}$ & $f_k$=1.1     & $f_k$=1.4     & $f_k$=1.7     & $f_k$=2       \\ \hline
0.99   & $-0.1062029i$ & $-0.1003153i$ & $-0.1080524i$ & $-0.1156363i$ \\ %
0.999  & $-0.0289520i$ & $-0.0276924i$ & $-0.0299319i$ & $-0.0320882i$ \\ %
0.9999 & $-0.0091981i$ & $-0.0088421i$ & $-0.0095723i$ & $-0.0102751i$ \\ \hline
\end{tabular}
\label{tab:ne_fk}
\end{table}

\begin{table}[h]
\caption{The dominant NE modes for $M=1$, $\Lambda=0.1$, $f_k=1.1$.}
\centering
\begin{tabular}{c c c c c}
\hline
$Q/Q_{MAX}$ & $a_0$=0.5     & $a_0$=1       & $a_0$=1.5     & $a_0$=2       \\ \hline
0.99   & $-0.1145442i$ & $-0.1096896i$ & $-0.1062029i$ & $-0.1040623i$ \\ %
0.999  & $-0.0311433i$ & $-0.0297991i$ & $-0.0289520i$ & $-0.0283644i$ \\ %
0.9999 & $-0.0098718i$ & $-0.0094589i$ & $-0.0091981i$ & $-0.0090168i$ \\ \hline
\end{tabular}
\label{tab:ne_a0}
\end{table}

\begin{figure*}[h]
    \centering
    \subfigure{
        \includegraphics[width=0.47\textwidth]{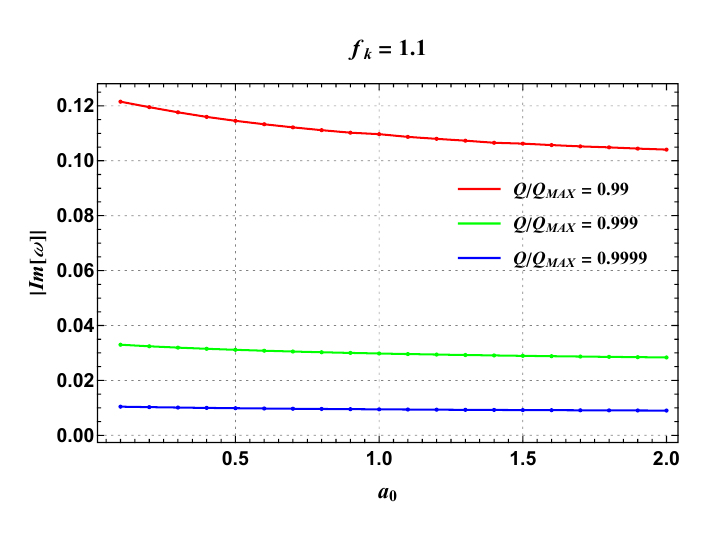}
    }\hfill
    \subfigure{
        \includegraphics[width=0.47\textwidth]{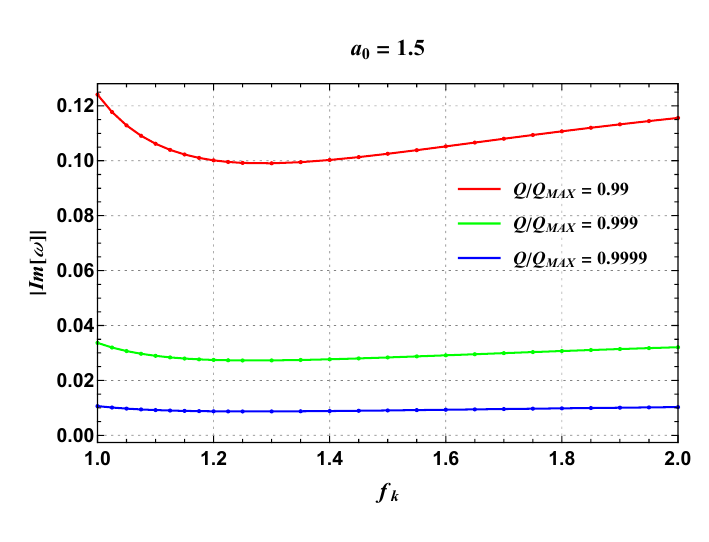}
    }
    \caption{The dominant NE modes damping rate as a function of $a_0$ and $f_k$, with $M=1$, $\Lambda=0.1$, $l=0$, and $n=0$. The left  plot and right plot show $-\rm{Im}(\omega)$ as functions of $a_0$ and $f_k$, respectively, for selected values of $Q/Q_\mathrm{max}$.}
    \label{fig:ne_parameter_dependence}
\end{figure*}

The corresponding dependence of the damping rate on the NED correction parameters is illustrated in Fig.~\ref{fig:ne_parameter_dependence}. At fixed $f_k$, $-\rm{Im}(\omega)$ decreases monotonically with increasing $a_0$. By contrast, the dependence on $f_k$ is nonmonotonic, with $-\rm{Im}(\omega)$ first decreasing and then increasing as $f_k$ varies from $1$ to $2$. As $Q$ approaches $Q_{\max}$, the damping rate decreases further, while its sensitivity to $a_0$ and $f_k$ gradually weakens.

\begin{figure*}[h]
    \centering
    \subfigure{
        \includegraphics[width=0.47\textwidth]{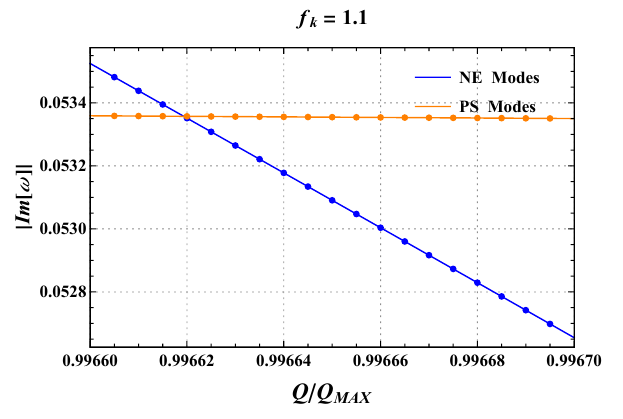}
    }\hfill
    \subfigure{
        \includegraphics[width=0.47\textwidth]{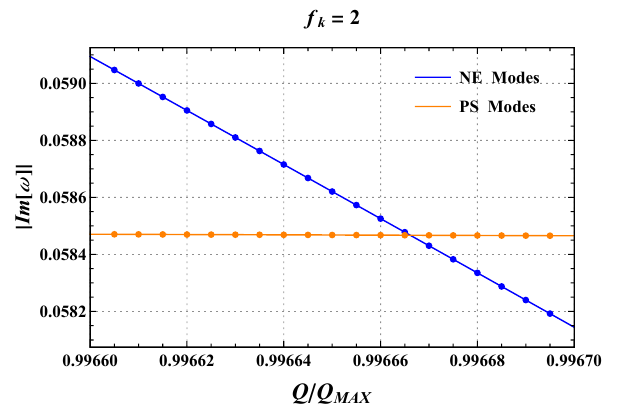}
    }
    \caption{Comparison of the dominant NE modes and dominant PS modes as functions of $Q$, with $M=1$, $\Lambda=0.1$, and $a_0=1.5$. The left  plot and right plot correspond to $f_k=1.1$ and $f_k=2$, respectively. }
    \label{fig:mode_crossing}
\end{figure*}

Having examined the parameter dependence of the PS and NE modes, we now turn to the competition between these two families of modes. Fig.~\ref{fig:mode_crossing} compares their damping rates as functions of $Q/Q_{\max}$ for $f_k=1.1$ and $f_k=2$. As $Q$ increases, the damping rate of the NE mode decreases monotonically, whereas that of the PS mode remains nearly constant. The intersection of the two curves determines the critical charge $Q_{\mathrm{cri}}$, above which the NE mode becomes dominant over the PS mode. In contrast to the RN-dS case, the critical charge here also depends on the NED correction parameters $a_0$ and $f_k$. The corresponding critical values are $Q_{\mathrm{cri}}/Q_{\max}\simeq0.99661933$ for $f_k=1.1$ and $Q_{\mathrm{cri}}/Q_{\max}\simeq0.99666613$ for $f_k=2$. These results indicate that increasing $f_k$ raises the critical charge required for the NE mode to dominate over the PS mode.

\subsection{Comparison with RN-dS black holes}
To further clarify the effects of the NED corrections on the QNM spectrum, we compare the fundamental PS modes of charged de Sitter black holes in CKG coupled to NED with those of classical RN-dS black holes, whose perturbation spectra have been extensively investigated~\cite{Cardoso2018,Mo2018,Dias2018,Dias2019}. The numerical results are obtained using the pseudospectral method.

\begin{figure*}[htbp]
    \centering
    \subfigure{
        \includegraphics[width=0.47\textwidth]{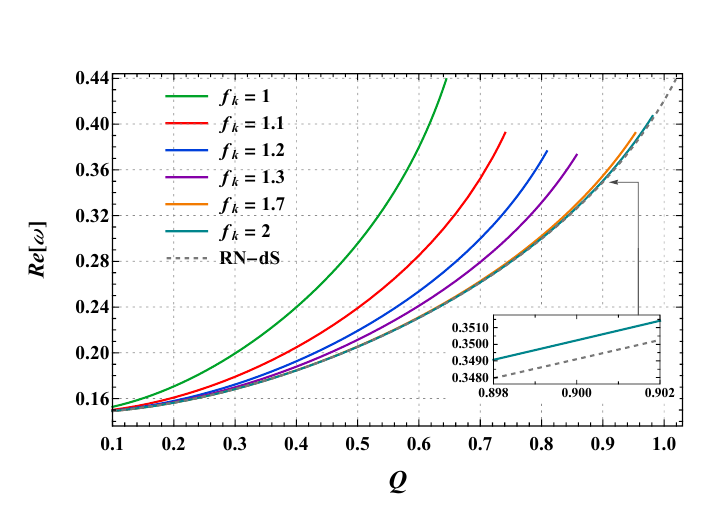}
    }\hfill
    \subfigure{
        \includegraphics[width=0.47\textwidth]{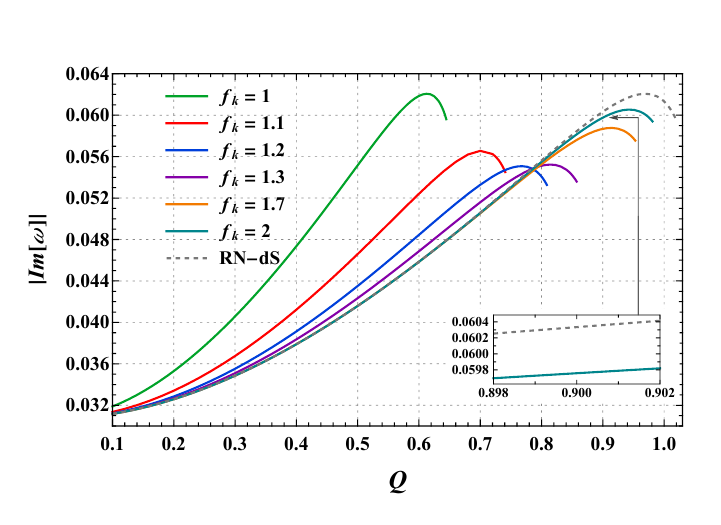}
    }
    \caption{Comparison of the fundamental photon-sphere modes of charged de Sitter black holes in CKG coupled to NED and classical RN-dS black holes, with $M=1$, $\Lambda=0.1$, $a_0=1.5$, and $l=2$. The left and right panels show $\rm{Re}(\omega)$ and $-\rm{Im}(\omega)$, respectively, as functions of $Q$.}
    \label{fig:charge_comparison}
\end{figure*}

\begin{figure*}[h]
    \centering
    \subfigure{
        \includegraphics[width=0.47\textwidth]{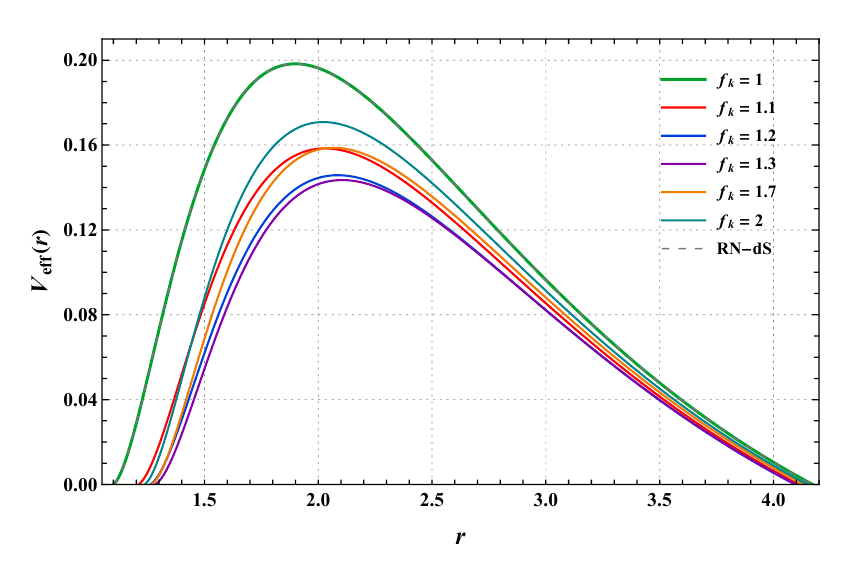}
    }\hfill
    \subfigure{
        \includegraphics[width=0.47\textwidth]{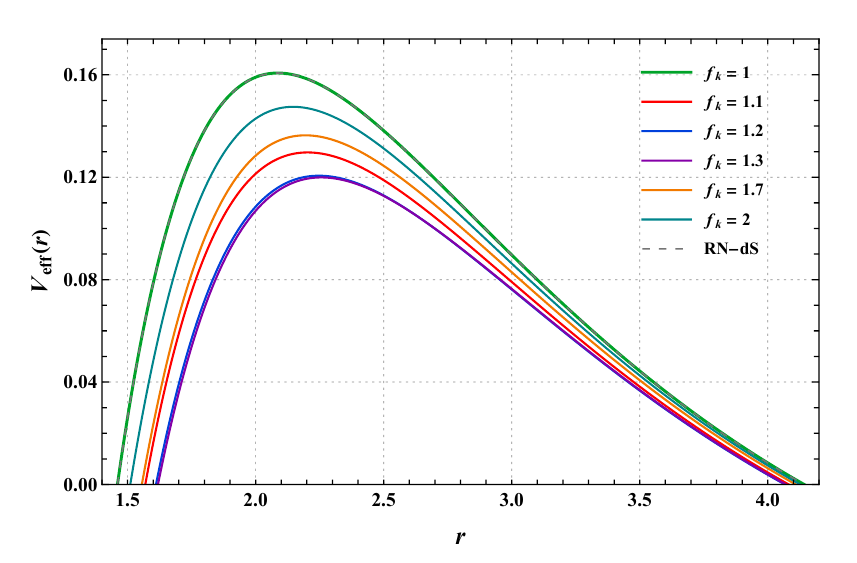}
    }
    \caption{Comparison of the effective potential $V_{\mathrm{eff}}(r)$ of charged de Sitter black holes in CKG coupled to NED and classical RN-dS black holes, with $M=1$, $\Lambda=0.1$, $a_0=1.5$, and $l=2$.For each value of $f_k$, the left and right panels show the effective potential $V_{\rm{eff}}(r)$ at $Q=Q_{\mathrm{peak}}$, where $Q_{\mathrm{peak}}$ denotes the charge at which $\rm{Re}(\omega)$ and $\rm{Im}(\omega)$ reach their respective maxima.}
    \label{fig:potential_comparison}
\end{figure*}

Fig.~\ref{fig:charge_comparison} compares the fundamental PS modes frequencies of the two black hole spacetimes as functions of $Q$ at fixed $\Lambda$. For both spacetimes, $\rm{Re}(\omega)$ increases monotonically with $Q$, whereas $-\rm{Im}(\omega)$ first increases and then decreases, indicating slower decay as extremality is approached.Interestingly, however, as the NED correction parameter $f_k$ increases, the peak values of both $\mathrm{Re}(\omega)$ and $-\mathrm{Im}(\omega)$ first decrease and then increase, with $Q_{\mathrm{peak}}$ denoting the charge at the peak of each curve. This is because the height of the effective potential barrier evaluated at the corresponding $(f_k, Q_{\mathrm{peak}})$ pairs also first decreases and then increases in Fig.~\ref{fig:potential_comparison}.For sufficiently large $f_k$, both curves become indistinguishable from those of the classical RN-dS black hole.

\begin{figure*}[htbp]
    \centering
    \subfigure{
        \includegraphics[width=0.47\textwidth]{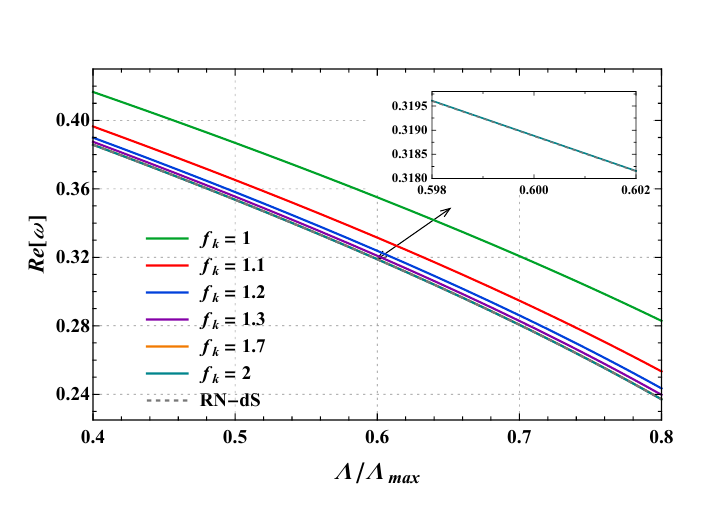}
    }\hfill
    \subfigure{
        \includegraphics[width=0.47\textwidth]{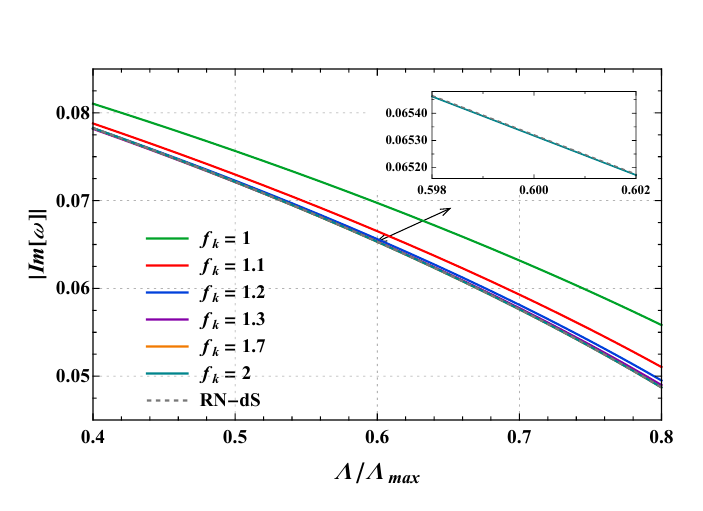}
    }
    \caption{Comparison of the fundamental photon-sphere modes of charged de Sitter black holes in CKG coupled to NED and classical RN-dS black holes, with $M=1$, $Q=0.4$, $a_0=1.5$, and $l=2$. The left and right panels show $\rm{Re}(\omega)$ and $-\rm{Im}(\omega)$, respectively, as functions of $\Lambda/\Lambda_{\max}$.}
    \label{fig:lambda_comparison}
\end{figure*}

To examine the influence of the cosmological constant, Fig.~\ref{fig:lambda_comparison} compares the fundamental PS modes frequencies as functions of $\Lambda/\Lambda_{\max}$ at fixed $Q$. In contrast to the comparison in Fig.~\ref{fig:charge_comparison}, both $\rm{Re}(\omega)$ and $-\rm{Im}(\omega)$ are larger for the modified black hole than for the classical RN-dS black hole over the parameter range considered. Nevertheless, both quantities decrease with increasing $\Lambda/\Lambda_{\max}$ in the two spacetimes, indicating that a larger cosmological constant leads to lower oscillation frequencies and slower damping.

\section{Grey-body factors}
Having investigated the QNM spectrum, we now turn to the scattering properties of charged de Sitter black holes in CKG coupled to NED. In particular, we examine the effects of the correction parameters $a_0$ and $f_k$ on the GBFs and assess the accuracy of the QNM-GBF correspondence by comparing its results with those obtained using the sixth-order WKB approximation.

Unlike the QNM problem discussed in the previous sections, the scattering problem is formulated with a real frequency $\Omega$ and different boundary conditions. The radial wave function satisfies
\begin{align}
\psi(r)\sim
\begin{cases}
T e^{-i\Omega r_*}, & r_*\to-\infty,\\
e^{-i\Omega r_*}+R e^{i\Omega r_*}, & r_*\to+\infty,
\end{cases}
\label{eq:scattering_boundary}
\end{align}
where $T$ and $R$ denote the transmission and reflection coefficients, respectively. The conservation of flux requires
\begin{align}
|T|^2+|R|^2=1.
\end{align}
The GBF for a given angular quantum number $l$ is therefore defined as
\begin{align}
|A_l|^2=|T|^2=1-|R|^2.
\end{align}

Within the sixth-order WKB approximation, the reflection coefficient can be expressed as
\begin{align}
R=\left(1+e^{-2i\pi\mathcal{K}}\right)^{-1/2},
\end{align}
where $\mathcal{K}$ is determined by
\begin{align}
\mathcal{K}
=i\frac{\Omega^2-V_0}{\sqrt{-2V_2}}
-\sum_{k=2}^{6}\Lambda_k(\mathcal{K}),
\end{align}
with $V_0$ denoting the maximum of the effective potential, $V_2$ its second derivative with respect to the tortoise coordinate at the maximum, and $\Lambda_k(\mathcal{K})$ the higher-order WKB correction terms.

Alternatively, the GBFs can be reconstructed from the QNM frequencies through the correspondence established in Ref.~\cite{konoplya2024}. By incorporating higher-order corrections in the large-$l$ expansion, the quantity $\mathcal{K}$ can be expressed in terms of the fundamental QNM frequency $\omega_0$ and the first overtone frequency $\omega_1$ as
\begin{align}
i\mathcal{K}=&\frac{\Omega^2-\rm{Re}(\omega_0)^2}{4\rm{Re}(\omega_0)\rm{Im}(\omega_0)}\left[1+\frac{\left(\rm{Re}(\omega_0)-\rm{Re}(\omega_1)\right)^2}{32\rm{Im}(\omega_0)^2}-\frac{3\rm{Im}(\omega_0)-\rm{Im}(\omega_1)}{24\rm{Im}(\omega_0)}\right]
\nonumber\\
&
-\frac{\rm{Re}(\omega_0)-\rm{Re}(\omega_1)}{16\rm{Im}(\omega_0)}-\frac{\left(\Omega^2-\rm{Re}(\omega_0)^2\right)^2}{16\rm{Re}(\omega_0)^3\rm{Im}(\omega_0)}\left[
1+
\frac{\rm{Re}(\omega_0)
\left(\rm{Re}(\omega_0)-\rm{Re}(\omega_1)\right)}
{4\rm{Im}(\omega_0)^2}
\right]
\nonumber\\
&+\frac{\left(\Omega^2-\rm{Re}(\omega_0)^2\right)^3}{32\rm{Re}(\omega_0)^5\rm{Im}(\omega_0)}\left[1+\frac{\rm{Re}(\omega_0)\left(\rm{Re}(\omega_0)-\rm{Re}(\omega_1)\right)}{4\rm{Im}(\omega_0)^2}\right.
\nonumber\\
&
\left.+\rm{Re}(\omega_0)^2\left(\frac{\left(\rm{Re}(\omega_0)-\rm{Re}(\omega_1)\right)^2}{16\rm{Im}(\omega_0)^4}-\frac{3\rm{Im}(\omega_0)-\rm{Im}(\omega_1)}{12\rm{Im}(\omega_0)}\right)\right]+\mathcal{O}\left(\frac{1}{l^3}\right).
\label{eq:ik-expansion}
\end{align}

\begin{figure}[h]
    \centering
    \setlength{\tabcolsep}{4pt}
    \renewcommand{\arraystretch}{0.8}

    \begin{tabular}{ccc}
        \includegraphics[width=0.31\textwidth]{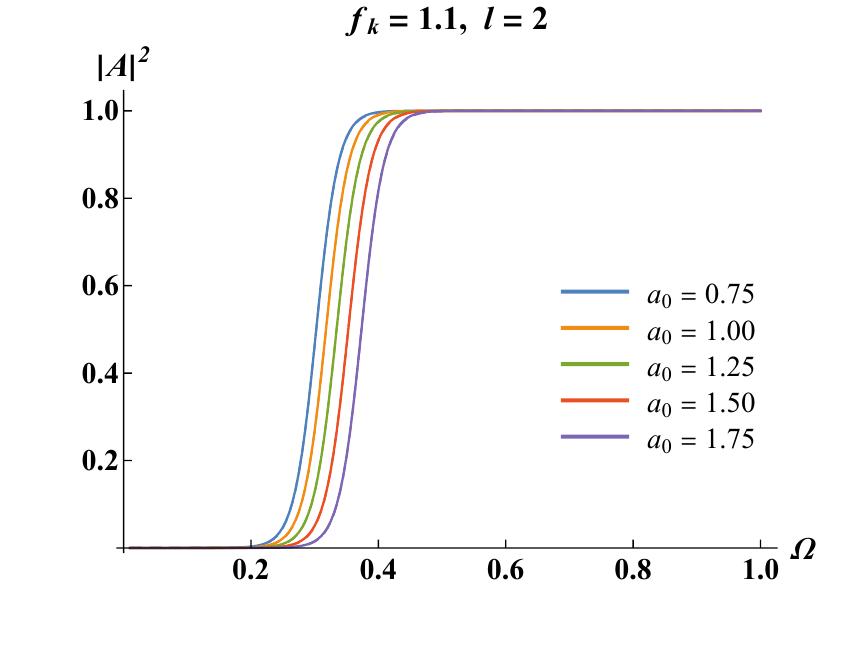} &
        \includegraphics[width=0.31\textwidth]{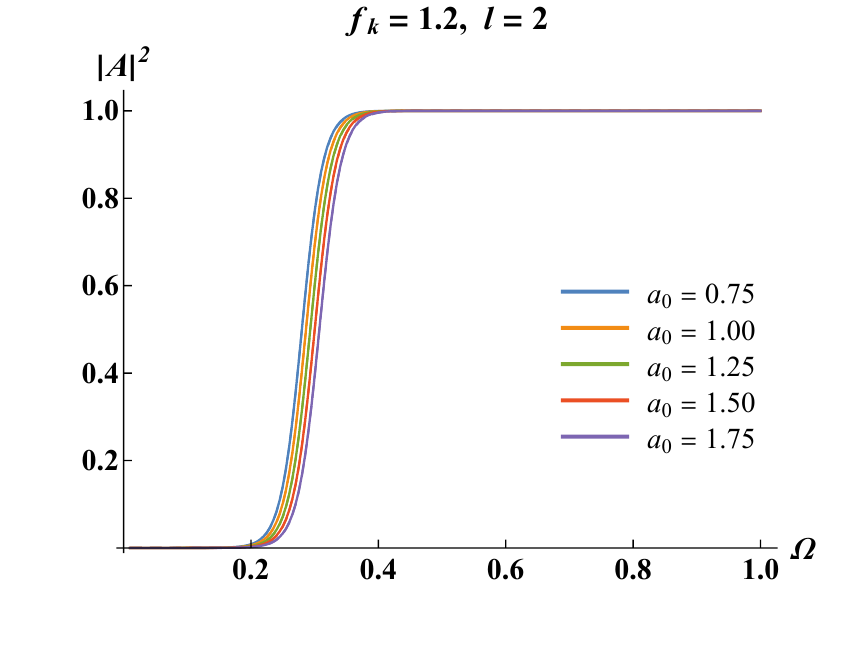} &
        \includegraphics[width=0.31\textwidth]{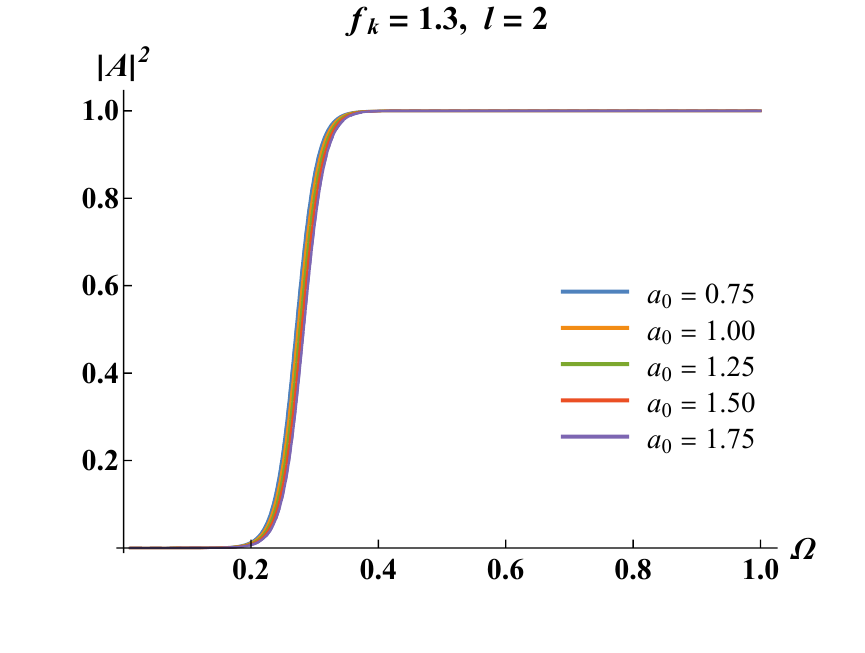} \\[6pt]

        \includegraphics[width=0.31\textwidth]{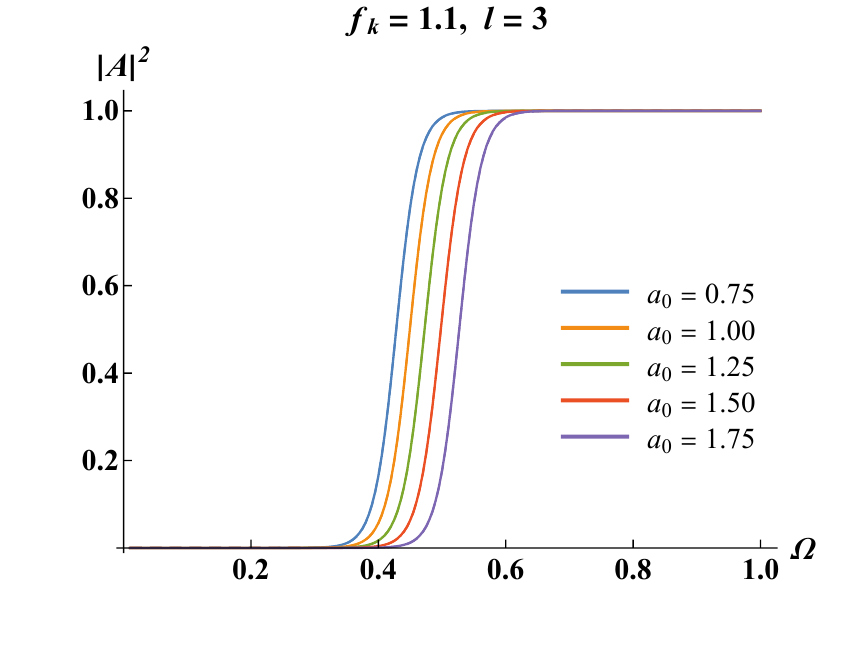} &
        \includegraphics[width=0.31\textwidth]{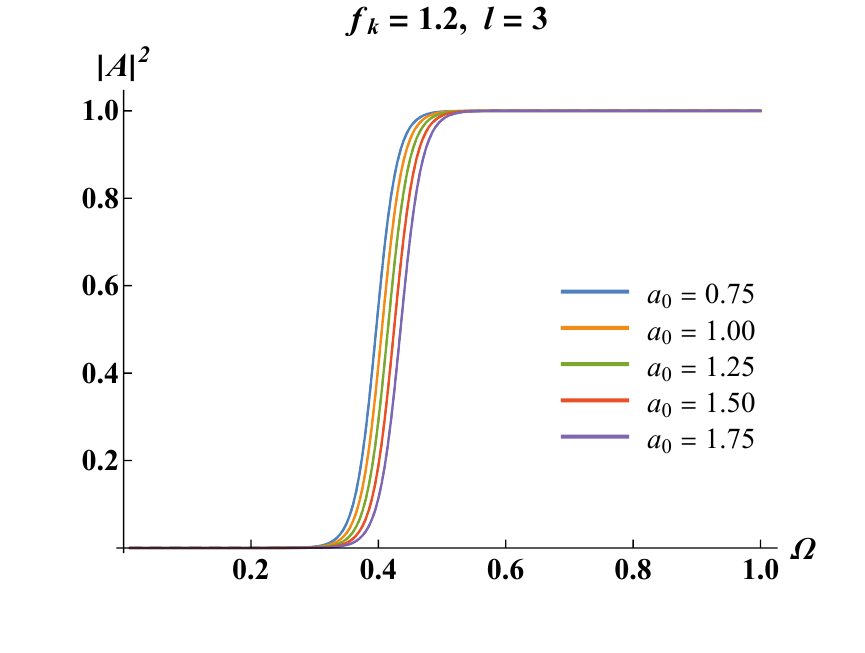} &
        \includegraphics[width=0.31\textwidth]{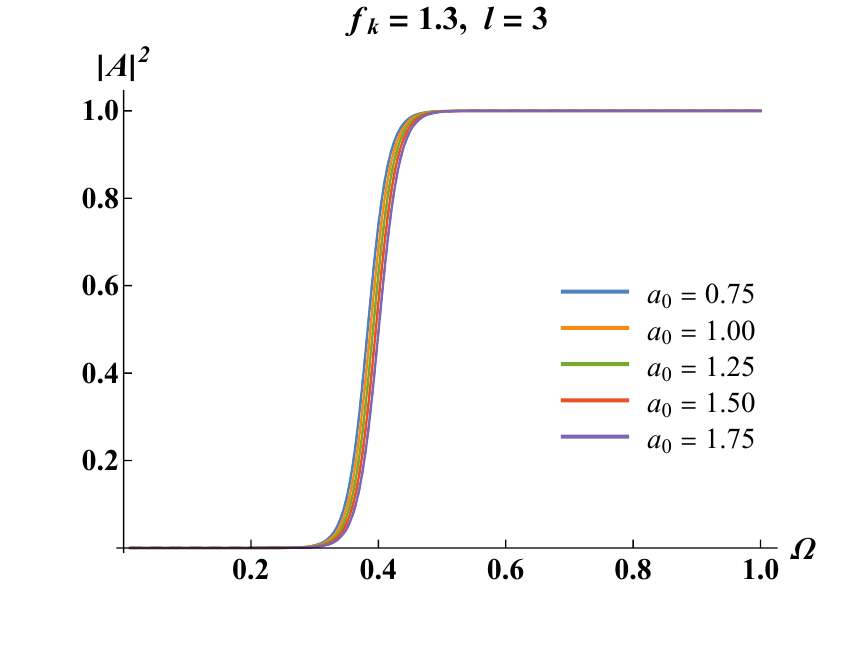} \\[6pt]

        \includegraphics[width=0.31\textwidth]{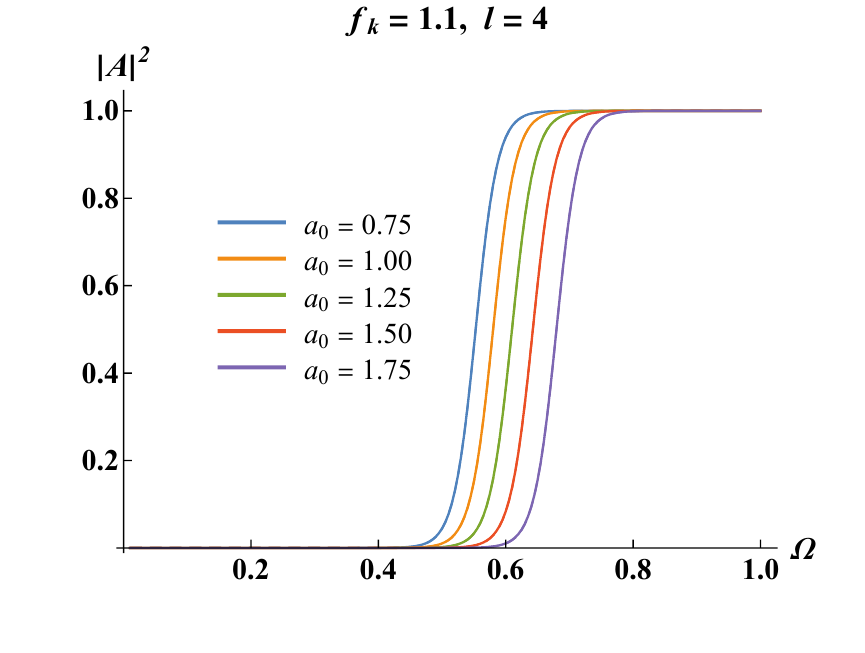} &
        \includegraphics[width=0.31\textwidth]{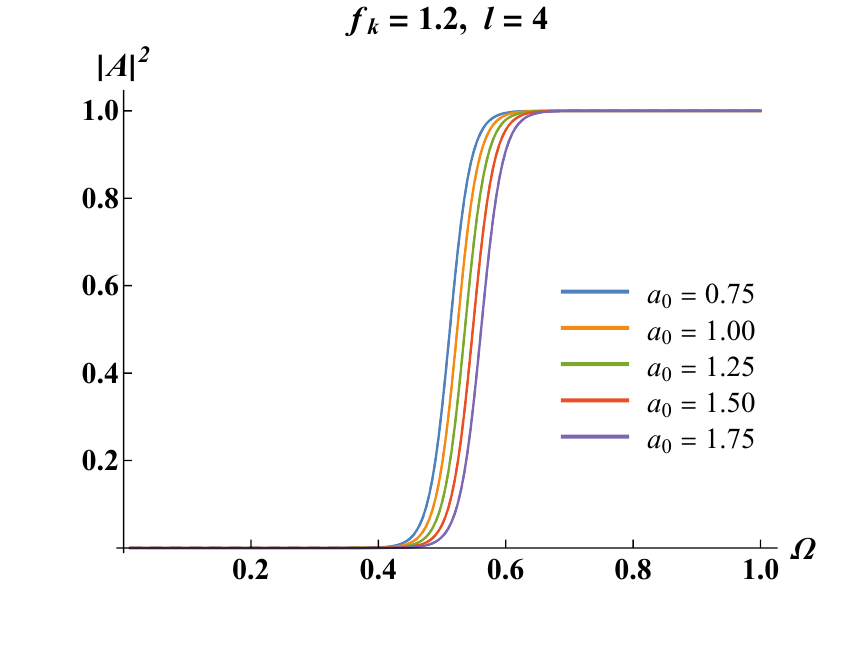} &
        \includegraphics[width=0.31\textwidth]{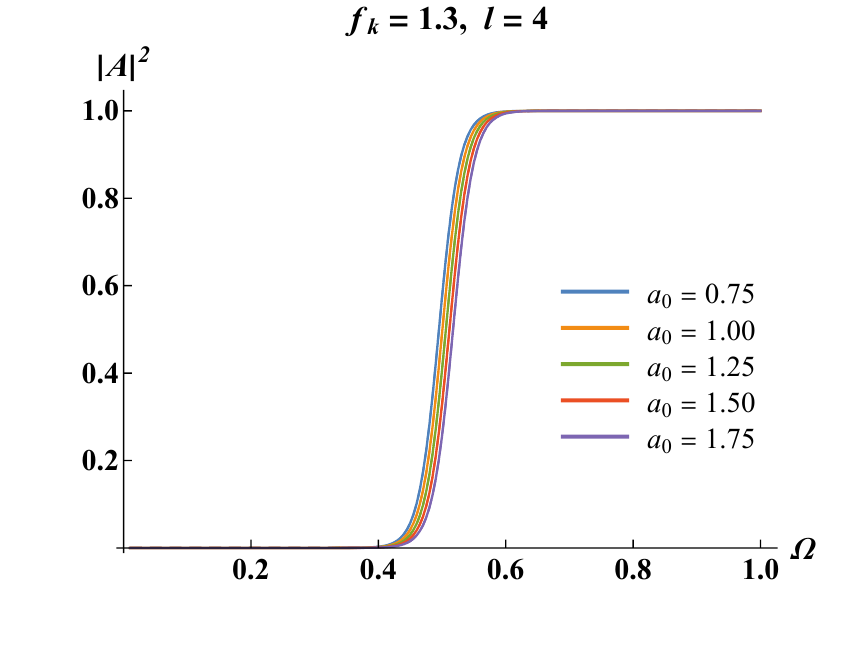}
    \end{tabular}

    \caption{GBFs reconstructed using the QNM-GBF correspondence for different values of $a_0$, $f_k$, and $l$, with $M=1$, $\Lambda=0.1$, and $Q=0.7$.}
    \label{fig:nine-panel1}
\end{figure}

To investigate the effects of the NED correction parameters on the scattering properties, Fig.~\ref{fig:nine-panel1} shows the GBFs reconstructed using the QNM-GBF correspondence for different values of $a_0$, $f_k$, and $l$. As the scattering frequency $\Omega$ increases, the GBFs increase from nearly zero to unity, reflecting the enhanced transmission probability of scalar waves through the effective potential barrier. At fixed $f_k$, increasing $a_0$ shifts the transition toward higher frequencies, whereas increasing $f_k$ at fixed $a_0$ produces the opposite effect. These behaviors are consistent with the dependence of the effective potential barrier on the NED correction parameters shown in Fig.~\ref{fig:potential}.This is because the higher the potential barrier, the higher the frequency required for transmission.

\begin{figure}[h]
    \centering
    \setlength{\tabcolsep}{4pt}
    \renewcommand{\arraystretch}{1.2}

    \begin{tabular}{ccc}
        \includegraphics[width=0.31\textwidth]{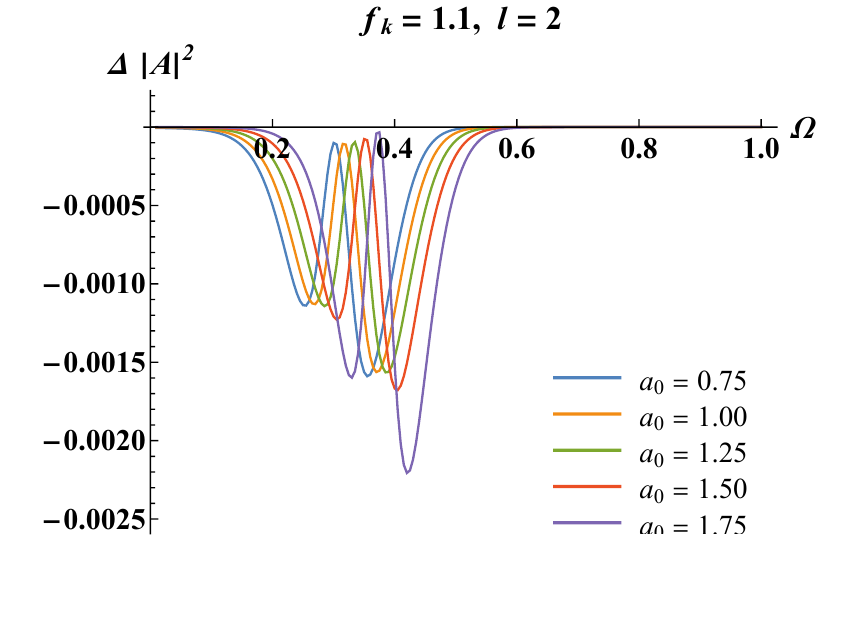} &
        \includegraphics[width=0.31\textwidth]{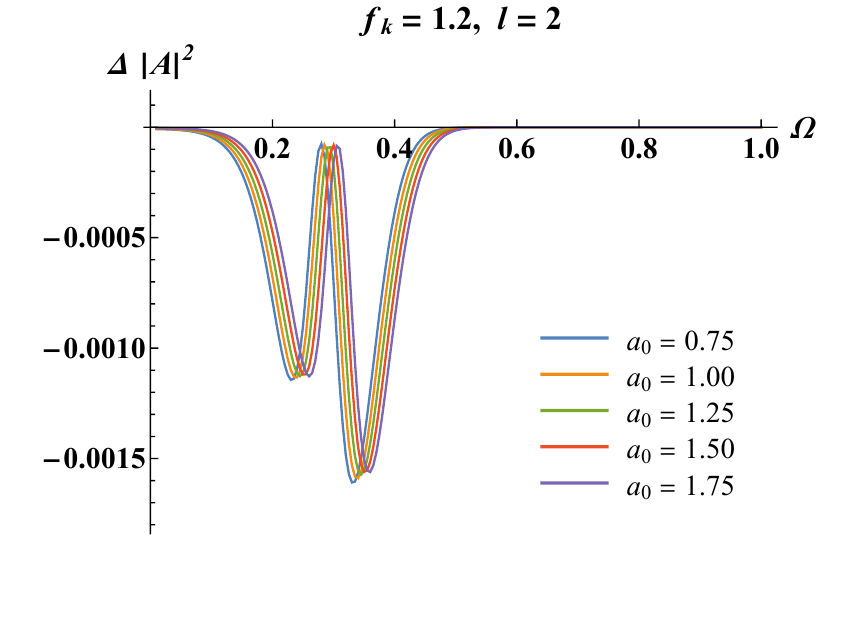} &
        \includegraphics[width=0.31\textwidth]{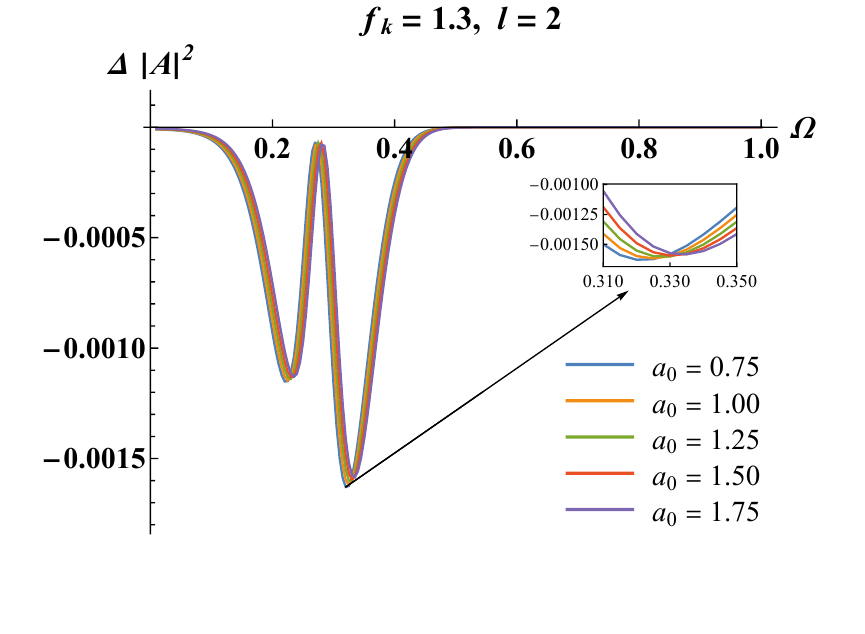} \\[6pt]

        \includegraphics[width=0.31\textwidth]{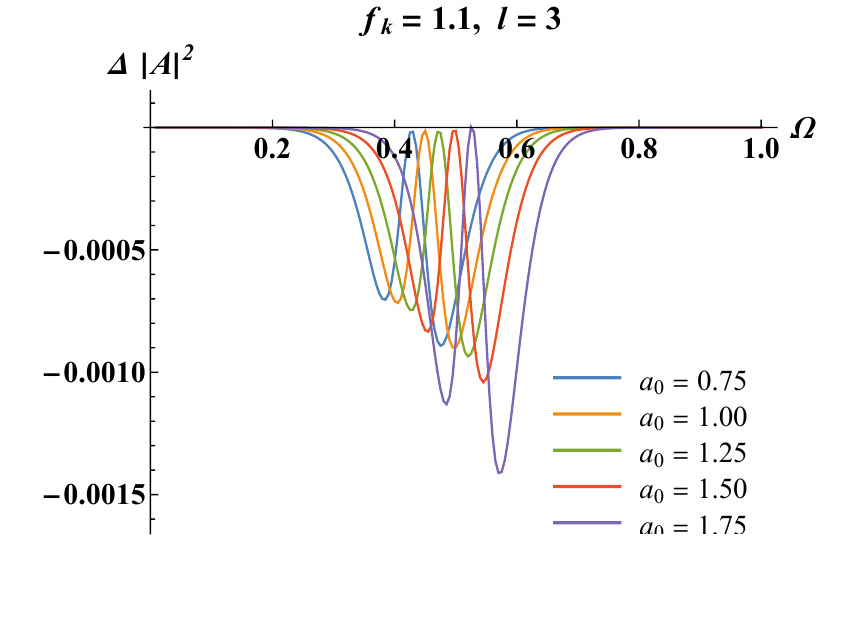} &
        \includegraphics[width=0.31\textwidth]{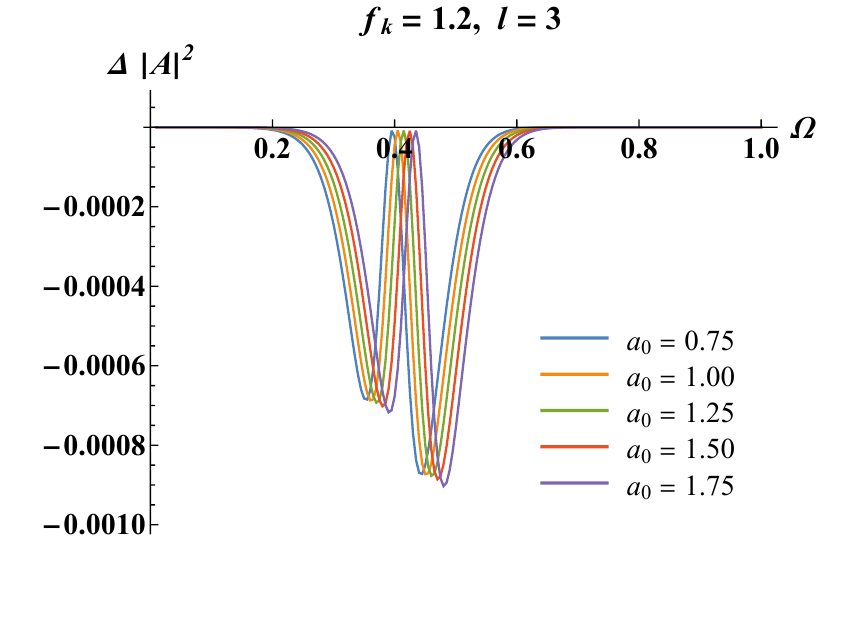} &
        \includegraphics[width=0.31\textwidth]{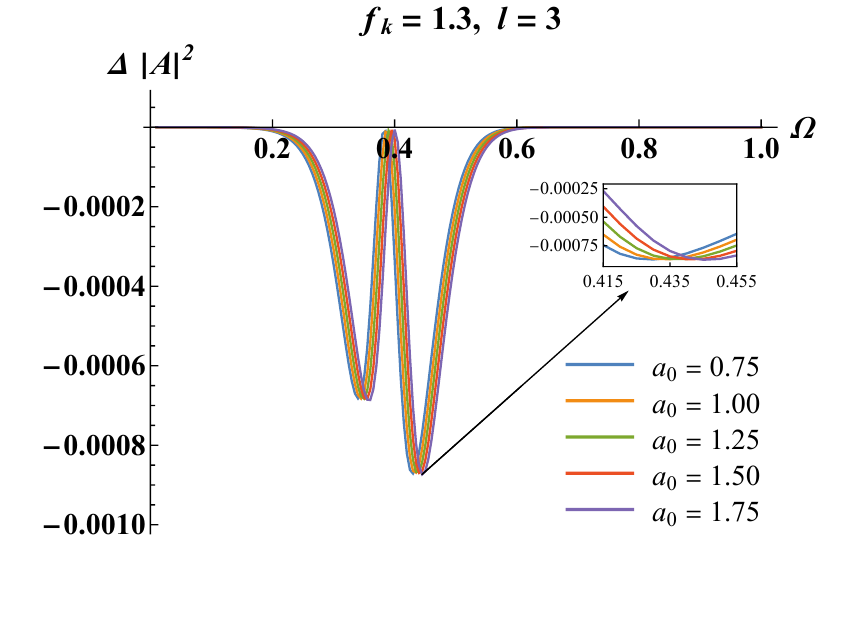} \\[6pt]

        \includegraphics[width=0.31\textwidth]{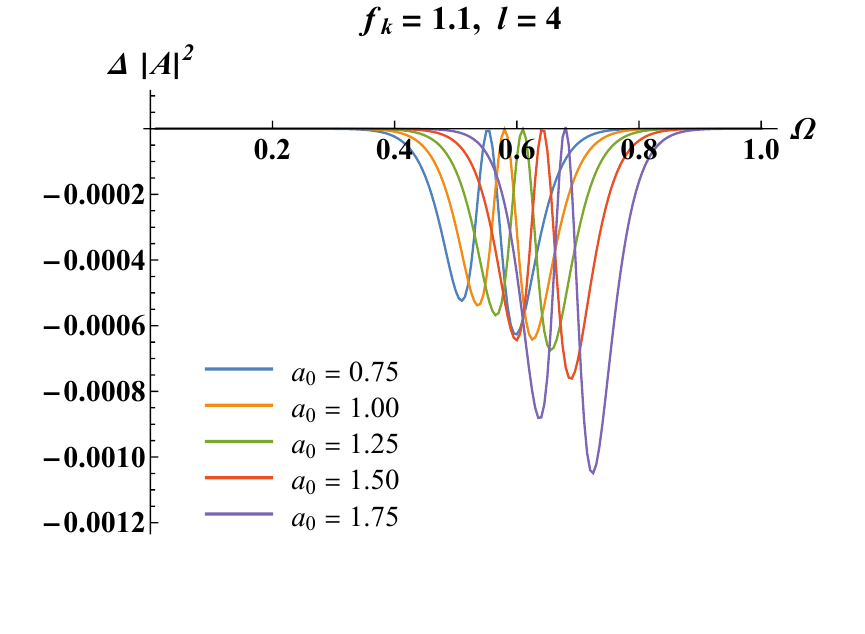} &
        \includegraphics[width=0.31\textwidth]{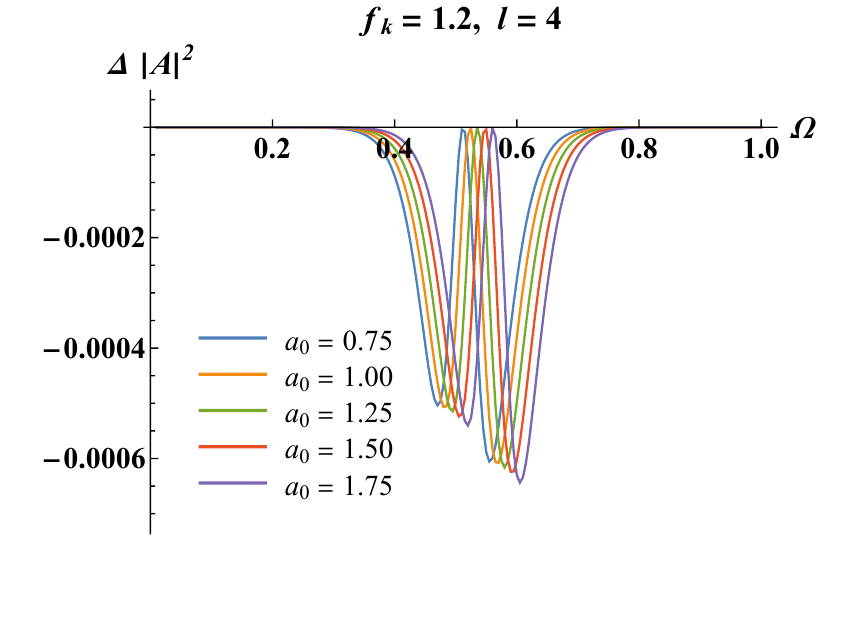} &
        \includegraphics[width=0.31\textwidth]{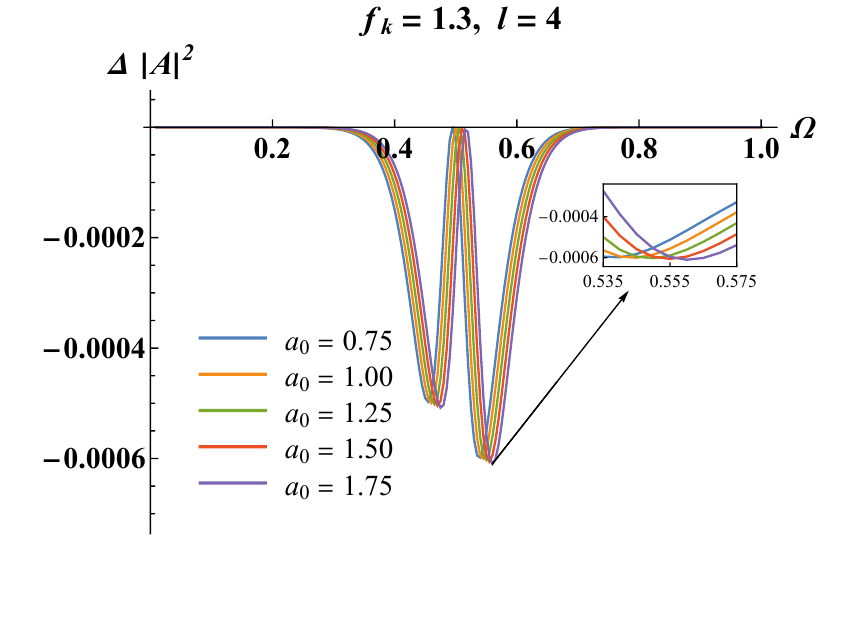}
    \end{tabular}

    \caption{Deviations between the GBFs reconstructed using the QNM-GBF correspondence and those calculated using the sixth-order WKB approximation for different values of $a_0$, $f_k$, and $l$, with $M=1$, $\Lambda=0.1$, and $Q=0.7$.}
    \label{fig:nine-panel2}
\end{figure}

To assess the accuracy of the correspondence, Fig.~\ref{fig:nine-panel2} presents the deviations between the GBFs reconstructed from the QNM frequencies and those calculated using the sixth-order WKB approximation. The corresponding maximum absolute deviations over the scattering frequency $\Omega$ are listed in Table~\ref{tab:max_abs_error} for different combinations of $a_0$, $f_k$, and $l$. The deviations remain small throughout the parameter range considered and decrease further as $l$ increases from $2$ to $4$. These results demonstrate that the QNM-GBF correspondence remains accurate for the charged de Sitter black holes considered here.

\begin{table*}[htbp]
\caption{Maximum absolute deviations over the scattering frequency $\Omega$ between the GBFs reconstructed using the QNM-GBF correspondence and those calculated using the sixth-order WKB approximation for different values of $a_0$, $f_k$, and $l$.}
\centering
\small
\setlength{\tabcolsep}{5pt}
\renewcommand{\arraystretch}{1.18}
\begin{tabular}{c|c|c|c|c|c|c|c|c|c}
\hline
 & \multicolumn{3}{c|}{$f_k=1.1$}
 & \multicolumn{3}{c|}{$f_k=1.2$}
 & \multicolumn{3}{c}{$f_k=1.3$} \\
\cline{2-10}
$a_0$
& $l=2$ & $l=3$ & $l=4$
& $l=2$ & $l=3$ & $l=4$
& $l=2$ & $l=3$ & $l=4$ \\
\hline
0.75 & 0.001589 & 0.000892 & 0.000626
     & 0.001608 & 0.000872 & 0.000605
     & 0.001629 & 0.000871 & 0.000598 \\
1.00 & 0.001562 & 0.000899 & 0.000642
     & 0.001589 & 0.000872 & 0.000608
     & 0.001618 & 0.000869 & 0.000600 \\
1.25 & 0.001564 & 0.000935 & 0.000675
     & 0.001573 & 0.000877 & 0.000616
     & 0.001602 & 0.000867 & 0.000602 \\
1.50 & 0.001678 & 0.001041 & 0.000761
     & 0.001560 & 0.000885 & 0.000624
     & 0.001594 & 0.000869 & 0.000606 \\
1.75 & 0.002206 & 0.001412 & 0.001049
     & 0.001561 & 0.000903 & 0.000643
     & 0.001584 & 0.000873 & 0.000610 \\
\hline
\end{tabular}
\label{tab:max_abs_error}
\end{table*}

\section{Conclusions}

In this work, we have investigated massless neutral scalar perturbations and the associated scattering properties of charged de Sitter black holes in CKG coupled to NED. We examined the effects of the NED correction parameters on the QNMs spectrum and GBFs, with particular attention to the competition between different families of QNMs and the applicability of the QNM--GBF correspondence.

For the PS modes, the pseudospectral method and the WKB approximation yield frequencies in close agreement. Increasing $a_0$ raises both the oscillation frequency and the damping rate, whereas increasing $f_k$ lowers both. The effect of nonlinear electrodynamic corrections weakens as $f_k$ increases.A comparison with classical RN--dS black holes shows that as $Q$ increases, the real part of the frequency increases, while the imaginary part first increases and then decreases. As $f_k$ increases, the curves shift downward and then upward. In both spacetimes, increasing the cosmological constant reduces both the oscillation frequency and the damping rate.

The near-extremal modes exhibit a different dependence on the NED correction parameters. Their damping rates decrease monotonically with increasing $a_0$ but vary nonmonotonically with $f_k$. We also find that the normalized critical charge $Q_{\mathrm{cri}}/Q_{\mathrm{max}}$ increases with $f_k$. Thus, the NED correction affects not only the QNM frequencies but also the transition between these two families of modes.

The parameter dependence of the GBFs mirrors that of the effective potential barrier. Increasing $a_0$ shifts the transmission region toward higher frequencies, whereas increasing $f_k$ shifts it toward lower frequencies. More importantly, the GBFs reconstructed from the fundamental QNM and the first overtone agree well with those obtained from the sixth-order WKB approximation. The agreement improves as $l$ increases. These results extend the QNM--GBF correspondence to charged de Sitter black holes in CKG coupled to NED. They provide further evidence for an intrinsic link between black hole perturbation spectra and scattering properties in modified spacetimes.

\section*{Acknowledgments}
This work is supported in part by the Sichuan Provincial Key Projects for Science-Education Integration (25LHJJ0097) and by the Sichuan Science and Technology Program (Grant No.~2026YFTX0027).

\renewcommand{\refname}{References}
\bibliographystyle{apsrev4-2}
\small\bibliography{refer}
\end{document}